\documentclass[10pt,conference]{IEEEtran}
\usepackage{cite}
\usepackage[hyphens]{url}
\usepackage{booktabs}
\usepackage{array}
\usepackage{xcolor}
\usepackage{flafter}
\usepackage{tikz}
\usetikzlibrary{positioning,arrows.meta,shadows,calc}
\definecolor{humfill}{HTML}{DCE8F5}\definecolor{humline}{HTML}{1F5A96}
\definecolor{agtfill}{HTML}{EEEEEE}\definecolor{agtline}{HTML}{8A8A8A}
\definecolor{oldline}{HTML}{B4561E}

\begin{document}
\bstctlcite{IEEEexample:BSTcontrol}

\title{Tracing Decisions to Value: Measuring What People Contribute When
Agents Build Software}

%% Anonymous version for review:
% \author{\IEEEauthorblockN{Anonymous Author(s)}}
\author{
  \IEEEauthorblockN{Shyam Agarwal}
  \IEEEauthorblockA{Carnegie Mellon University\\Pittsburgh, PA, USA}
  \and
  \IEEEauthorblockN{Hideaki Hata}
  \IEEEauthorblockA{Shinshu University\\Nagano, Japan}
  \and
  \IEEEauthorblockN{Andrew Macvean}
  \IEEEauthorblockA{Google\\Seattle, WA, USA}
  \and
  \IEEEauthorblockN{Andr\'e N. Meyer}
  \IEEEauthorblockA{University of Zurich\\Zurich, Switzerland}
  \and
  \IEEEauthorblockN{Audris Mockus}
  \IEEEauthorblockA{University of Tennessee\\Knoxville, TN, USA}
  \and
  \IEEEauthorblockN{Gail C. Murphy}
  \IEEEauthorblockA{University of British Columbia\\Vancouver, BC, Canada}
  \and
  \IEEEauthorblockN{Olivier Nourry}
  \IEEEauthorblockA{Osaka University\\Osaka, Japan}
  \and
  \IEEEauthorblockN{Agnia Sergeyuk}
  \IEEEauthorblockA{JetBrains Research\\Belgrade, Serbia}
  \and
  \IEEEauthorblockN{Bogdan Vasilescu}
  \IEEEauthorblockA{Carnegie Mellon University\\Pittsburgh, PA, USA}
}

\maketitle

\begin{abstract}
  As coding agents take on more of the implementation work, software work
  shifts left, and the main contribution of engineers becomes the decisions
  that steer the agents, such as what to build, which design constraints to
  impose, and how to set up the harness around an agent. Frameworks such as
  DORA, SPACE, and DX Core~4 measure software delivery and developer
  experience, but not these decisions or the value that follows from them.
  We argue that productivity measurement should shift left as well, because
  higher productivity will mean making better decisions. Decision research
  and value-based software engineering offer theoretical foundations, but
  decisions often went unrecorded and alternatives unbuilt, which made their
  value difficult to estimate. Agents could help with both problems: they
  leave written traces of decisions, and they make alternatives cheap enough
  to build and compare. We pose three open questions: how to identify
  decisions automatically in these traces, how to estimate their value, and
  which decisions people should make and which they can delegate to agents.

\end{abstract}

\section{Introduction}
\label{sec:intro}

\looseness=-1
Software work is shifting left. As coding agents take on more of the
implementation, testing, and review, engineers' work moves toward the
earlier stages of development, where they make the \textit{decisions} that
steer the agents. Engineers and their managers decide which features to add
or retire, which
architecture and data model the agents must build on, which changes a
person reviews before merging, and how to set up the harness around the
agents, i.e., their instructions, tools, permissions, and checks. Wherever a request
is silent, the agent chooses, so every gap is also a decision, made by a
person, by an agent, or by
default~\cite{murphy2026unknowable,storey2026technical}. We expect such
decisions (Section~\ref{sec:decisions}) to become the main contribution of
engineers.

Productivity measurement has not yet shifted with the work. Established
frameworks mainly measure what teams deliver and how developers experience
the work: DORA covers how quickly and reliably teams ship
changes~\cite{accelerate2018}, SPACE covers satisfaction, activity, and
collaboration~\cite{space2021}, and DX Core~4 covers speed, effectiveness,
quality, and business impact~\cite{noda2024core4}. With agents, a
growing share of what these frameworks measure is produced by the agents. For
example, pull
requests per developer roughly doubled within ten months after one
enterprise mandated AI use~\cite{he2026mandate}, and a study of over half
a million GitHub developers associated using interactive AI agents with a
958\% increase in lines of code~\cite{demirer2026writing}. However, in the
same study, releases grew by only about 20\%, and across four software
marketplaces, monthly new apps roughly doubled while use of new apps did
not increase~\cite{demirer2026writing}. Established metrics barely cover
value or outcomes~\cite{meyer2026compass}, and none records which apps
people decided to build, which tasks they handed to an agent, or which
changes they chose to release.

\looseness=-1
\emph{We argue that productivity frameworks should shift left as well, and
measure the decisions people make.} If decisions become most of what engineers soon
contribute, then higher productivity means making better decisions, i.e.,
decisions that lead to more value for individuals, products, and
organizations (Section~\ref{sec:value}). Software
engineering research has studied decisions, mostly as architecture decisions,
but has focused on the decision process much more than on its
outcome~\cite{razavian2019empirical}. Proponents of value-based software
engineering argued two decades ago that engineering choices should be
judged by the value they create~\cite{boehm2003value}, but two obstacles
stood in the way. Most decisions were never recorded, or only in passing:
in 260 Firefox issue reports, developers mostly recorded context and the
chosen solution, with little assessment~\cite{hesse2016documented}, and
about half of the open-source repositories that use architecture decision
records contain five or fewer~\cite{buchgeher2023using}. And the
alternatives not chosen were never built, so the value of a choice could
not be compared with anything. Agents weaken both obstacles. They leave
written traces of requests, plans, and choices that once stayed in
people's heads, and they make alternatives cheap to build.

We pose three questions for research on measuring decisions
(Section~\ref{sec:questions}). First, how might we identify decisions
automatically in the traces of agentic work, so that they can be measured
at scale? Second, how might we estimate the value of a decision, to the
business and otherwise? Third, which decisions matter most for people to
make, and which can they delegate to agents?

\section{Decisions Left to People}
\label{sec:decisions}

\begin{figure}[t]
  \centering
  \begin{tikzpicture}[
  font=\scriptsize,
  col/.style={font=\scriptsize\bfseries, inner sep=1pt},
  trc/.style={draw=agtline, rounded corners=2pt, fill=agtfill, align=left, text width=19mm, inner sep=2pt},
  dec/.style={draw=humline, rounded corners=2pt, fill=humfill, align=center, text width=19mm, minimum height=5.2mm, inner sep=1.5pt},
  val/.style={draw=oldline, rounded corners=2pt, fill=white, align=center, text width=21mm, minimum height=7mm, inner sep=1.5pt},
  alt/.style={draw=humline, dashed, rounded corners=2pt, fill=white, align=center, text width=23mm, inner sep=1.5pt},
  arr/.style={-{Stealth[length=1.4mm,width=1.2mm]}, semithick, draw=black!70},
  rq/.style={font=\scriptsize\itshape, text=black!65, inner sep=1pt}
]
% ---- columns ----
\node[col] at (0,1.55) {Traces};
\node[col] at (3.05,1.55) {Decisions};
\node[col] at (6.1,1.55) {Value};
% ---- traces ----
\node[trc] (t) at (0,0.15) {Prompts, agent\\trajectories\\[1pt]Instruction files\\[1pt]Design docs, ADRs\\[1pt]Meetings, issues\\[1pt]Forks, dashboards};
% ---- decisions ----
\node[dec] (d1) at (3.05,1.02) {\textbf{Product}: what to build};
\node[dec] (d2) at (3.05,0.38) {\textbf{Technical}: how};
\node[dec] (d3) at (3.05,-0.24) {\textbf{Process}: how\\the work is done};
\node[dec] (d4) at (3.05,-0.86) {\textbf{Delegation}: who decides};
\node[font=\scriptsize\itshape, text=black!60, align=center] (who) at (3.05,-1.38) {by a person, an agent, or default};
% ---- alternatives ----
\node[alt] (alt) at (3.05,-2.1) {Alternatives not taken\\(A/B tests, $n$ versions)};
% ---- value ----
\node[val] (v1) at (6.1,0.95)  {\textbf{Individual}\\skill, learning};
\node[val] (v2) at (6.1,0.07)  {\textbf{Product}\\behavior, debt,\\options for change};
\node[val] (v3) at (6.1,-0.81) {\textbf{Organization}\\revenue, cost, risk};
% ---- arrows ----
\draw[arr] (t.east) -- node[rq, above] {identify} ($(d2.west)!0.5!(d3.west)$);
\draw[arr] ($(d2.east)!0.5!(d3.east)$) -- node[rq, above] {value} (v2.west);
\draw[arr, dashed] (alt.east) -| node[rq, pos=0.75, right, align=left] {counter-\\factual} (v3.south);
\draw[arr] (v1.west |- d1.east) -- node[rq, above, align=center] {make or\\delegate} (d1.east);
\end{tikzpicture}
  \caption{Traces of agentic work reveal decisions of four kinds. Their
    value appears for individuals, products, and organizations, and can be
    estimated by comparing a decision with alternatives that agents build.
    Estimates of value show which decisions people should make and which
  they can delegate.}
  \label{fig:agenda}
\end{figure}
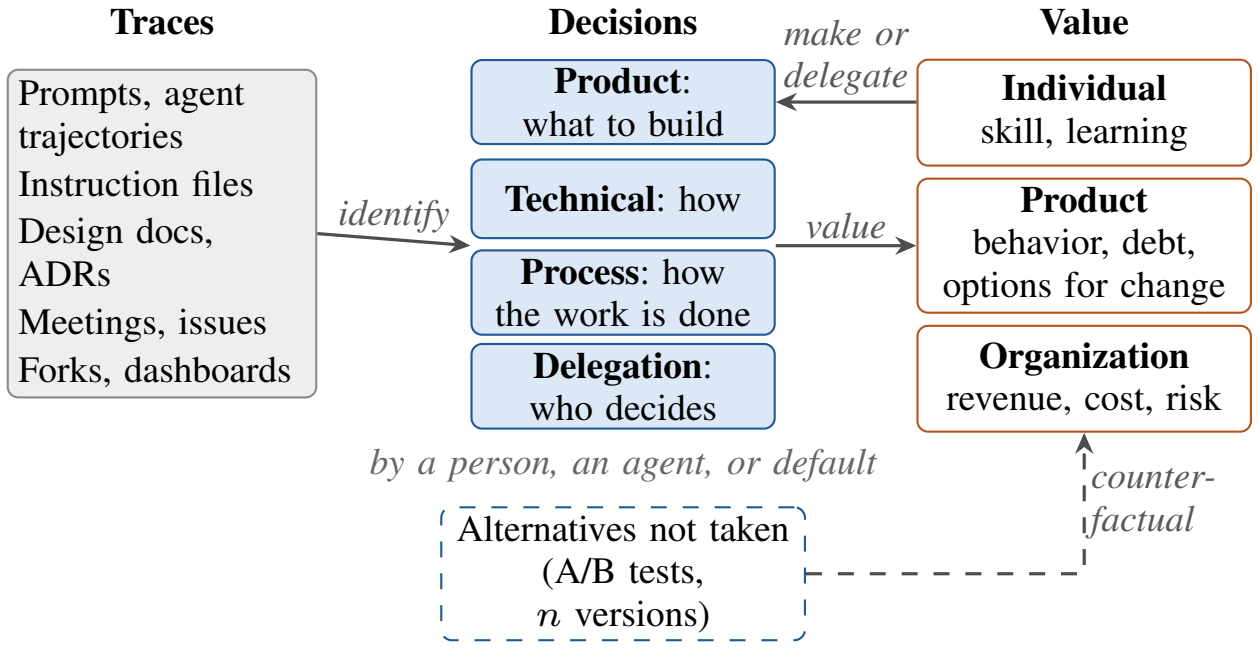

\emph{What counts as a decision.} We define a decision as a commitment to
one course of action when others were available, made at an identifiable
time by a person or an agent, with consequences that can be observed
later. A decision differs from the actions that carry it out: a developer
who retires a feature makes one decision, which an agent may implement in
a dozen commits. Many code properties that look chosen were never consciously
decided~\cite{ralph2016characteristics}. We count these as decisions too when a
different choice was available and would have had different consequences,
because their value can be measured even if no one weighed them.

\looseness=-1
\emph{Kinds and deciders.} We distinguish four kinds of decisions
(Fig.~\ref{fig:agenda}, Table~\ref{tab:decisions}): \emph{product} decisions
about what to build,
\emph{technical} decisions about how to build it, \emph{process} decisions
about how the work is done, and \emph{delegation} decisions about who makes
the other three and with how much autonomy. Each kind can be made by a person,
by an agent that reports it, or by default, when no one realized a choice
existed and the agent chose whatever its training suggested. Decisions made
by default are the hardest to see, and they add to what
Storey calls intent debt, the absence of explicit rationale, goals, and
constraints~\cite{storey2026technical}. The four kinds overlap, and others
may be needed.

\emph{An example.} A team at a health clinic asks an agent to add
text-message appointment reminders to its booking service. Managers
decided to build the feature to reduce missed appointments (product). A
developer kept the clinic's existing messaging provider over the one the
agent proposed (technical), merged without a second reviewer because the
tests passed (process), and let the agent choose when reminders go out
(delegation). By default, the agent copied patients' phone numbers into
the analytics database to report delivery rates, although the clinic's
privacy policy forbids it and the agent's instructions did not say so. Judged
by delivery
metrics, the team had an excellent week. None of these decisions, or what
they will cost or earn, appears in those numbers.

\begin{table*}[t]
  \caption{Four kinds of decisions left to people when agents build
  software: where traces appear, signals of value, and counterfactuals.}
  \label{tab:decisions}
  \footnotesize
  \setlength{\tabcolsep}{3pt}
  \renewcommand{\arraystretch}{0.95}
  \begin{tabular}{@{}>{\raggedright\arraybackslash}p{0.115\linewidth}>{\raggedright\arraybackslash}p{0.22\linewidth}>{\raggedright\arraybackslash}p{0.195\linewidth}>{\raggedright\arraybackslash}p{0.20\linewidth}>{\raggedright\arraybackslash}p{0.215\linewidth}@{}}
    \toprule
    \textbf{Kind} & \textbf{Examples} & \textbf{Traces} &
    \textbf{Value signals} & \textbf{Counterfactual} \\
    \midrule
    \textbf{Product} \newline \emph{what to build} &
    Features to add, keep, or retire &
    Issues, design docs, meeting transcripts, prompts &
    Usage, revenue, user retention, support load &
    A/B tests of agent-built feature variants \\
    \addlinespace[1pt]
    \textbf{Technical} \newline \emph{how to build it} &
    Architecture, infrastructure, libraries, data model, modularity &
    Decision records (ADRs), agent plans and trajectories, forks &
    Performance, incidents, cost of later change, tokens &
    $N$ agent-built variants on a shared workload or in simulation \\
    \addlinespace[1pt]
    \textbf{Process} \newline \emph{how work is done} &
    Human review or not, what gets documented, merge gates &
    CI configuration, instruction files, review logs &
    Escaped defects, rework, time to detect faults, review effort &
    Process rules randomized across changes or teams \\
    \addlinespace[1pt]
    \textbf{Delegation} \newline \emph{who decides} &
    Agent harness and escalation rules, people vs.\ token budget, team
    composition &
    Instruction files, permission settings, budgets, staffing &
    All of the above, plus people's skill and learning &
    Teams or projects with different delegation policies \\
    \bottomrule
  \end{tabular}
\end{table*}

\section{The Value of Decisions}
\label{sec:value}

We call a decision better than its alternatives when more value can be
expected to follow from it. This value can appear for the \emph{individual},
as skill gained
or lost; for the \emph{product}, as behavior, technical debt, and options
for later change; and for the \emph{organization}, as revenue, cost, and
risk, or, in open source, as adoption and contributor retention. For the
clinic, that means fewer missed appointments, the price of each message,
and its exposure under privacy law.

Three problems make this value hard to measure. First, it arrives late and
through many decisions at once: missed appointments may drop within weeks,
while the copied phone numbers may come to light only in an audit years
later. Second, outcomes depend on chance, and people who know an outcome
judge the decision behind it more harshly when the outcome was
poor~\cite{baron1988outcome}, so decision quality has to be judged by
what was known at the time. Third, value is relative to the
alternatives not taken. Companies that run online experiments estimate this
counterfactual by
building variants and randomizing users among
them~\cite{kohavi2020trustworthy}, but only for changes cheap enough to
build twice.

Agents make alternatives cheap enough to build for larger decisions.
Knight and Leveson showed that independently written versions of one
specification fail together more often than chance
predicts~\cite{knight1986experimental}, and Ron et al.\ found the same
correlated failures
when they replicated the study with 48 agent-written versions, many at places
where the specification was hard or ambiguous~\cite{ron2026nversion}. This
suggests that variants that disagree could point to decisions a
specification left open, and variants that agree on the same error to
decisions made by default. For a decision that is costly to reverse, such
as a data model, a team could build two or three variants, run them on the
same workload or with real users, and estimate the value of the choice
before committing to it.

\section{Open Questions}
\label{sec:questions}

\emph{How might we identify decisions automatically in the traces of
agentic work?} Prompts,
agent trajectories, instruction files, design documents, and meeting
transcripts all record decisions, and much of the rationale for everyday
decisions is in conversations~\cite{dearstyne2026dark}. Researchers could
use LLMs to extract candidate decisions at scale, but it is open whether
people even agree on
what counts as a decision when they label the same trace, and product,
process, delegation, and default decisions are likely to be harder to
extract than technical ones. Decision traces also record people's
judgment, which raises questions of consent and surveillance.

\emph{How might we estimate the value of a decision?} Candidate designs
include linking mined decisions to outcomes organizations already
measure, comparing similar decisions made differently, building agent
variants at a decision point, and evolving variants in simulation. Each
must separate the quality of a decision from the chance in its outcome.
Business value may be the easiest to estimate, because organizations
already record revenue, cost, and user retention. Value of other kinds is harder
to estimate, because organizations do not usually record the skill people
gain or lose when they delegate a decision, and a decision's effects on the
product, such as technical debt, may appear only when the code is next
changed. For productivity frameworks, the test is whether measures of decisions predict
later value better than counts of output.

\emph{Which decisions should people make, and which can they delegate?}
Where agent-built variants of a choice perform alike, the choice could be
left to an agent, so the spread of outcomes across variants may show which
decisions matter most. Early evidence suggests that developers
are less willing to let AI act on tasks they are accountable
for~\cite{choudhuri2026autonomy} and that
agent-first repositories with committed AI configuration files, which
record some delegation decisions, show about half the growth in code
complexity~\cite{denisovblanch2026markdown}. Agents could also log the
decisions they make and flag those made by default. It is open whether
people who delegate a kind of decision lose the skill to make it. How a
team splits its budget between people and tokens is also a delegation
decision, because the fewer people it employs for a given amount of agent
work, the more decisions are left to agents or made by default.

\section{What We Need to Move Forward}
\label{sec:plans}

We separated decisions from actions (Section~\ref{sec:decisions}), but we
are seeking input on whether \textit{decision} is the right unit, or
whether another concept, such as the intent behind a change or (a human's
or agent's) action, captures our goals better. We would also welcome help
in two areas.

\textbf{Expertise.} Judgment and decision-making research offers ways to
rate a decision independently of its outcome. Causal inference and
experimentation research offers designs that attribute delayed, confounded
outcomes to single decisions, e.g., staggered rollouts. Research on
n-version programming can establish how much diversity among agent-built
variants is needed to estimate the value of a decision. Behavioral
economics and management research can explain how organizations weigh
decisions whose value arrives late.

\textbf{Data.} The central need is traces of decisions (agent prompts and
trajectories, decision records, design documents, meeting transcripts)
linked to outcomes that organizations already capture, such as revenue or
user retention. Open datasets of agent pull requests mostly record what the
agents did, but not the prompts and plans behind a change or its outcomes.
Teams that roll out process or delegation rules in stages
would allow comparisons of similar decisions made differently.

\emph{Acknowledgments.} The ideas were discussed at NII Shonan Meeting
No.~257. The authors used AI (Claude Code, GPT-6 Astra) to help draft text
and figures. The authors made all research decisions, checked every
output, and are fully responsible for the paper.

\bibliographystyle{IEEEtran}
\bibliography{references}

\end{document}